\documentclass[conference,a4paper]{IEEEtran}

\usepackage[a4paper,left=16.5mm,right=16.5mm,top=19mm,bottom=44mm]{geometry}
\usepackage{cite}
\usepackage{microtype}
\usepackage{amsmath,amssymb,amsfonts,amsthm}
\usepackage{algorithmic}
\usepackage{graphicx}
\usepackage{textcomp}
\usepackage{xcolor}
\usepackage[ruled]{algorithm2e}
\usepackage[normalem]{ulem}
\usepackage{xspace}
\usepackage{float}
\usepackage[capitalize]{cleveref}
\usepackage{enumitem}
\usepackage{booktabs}
\usepackage{comment}
\usepackage{balance}

\usepackage[printonlyused]{acronym}
\acrodef{bgc}[BGC]{Byzantine-resilient Gradient Coding}

\newtheorem{lemma}{Lemma}

\newtheorem{definition}{Definition}
\newtheorem{remark}{Remark}

\newcommand{\scalpgrad}[1][\gind]{\ensuremath{g_{#1}}\xspace}
\newcommand{\scalnoisyiresp}{\ensuremath{{\widetilde{z}}}\xspace}
\newcommand{\scaliresp}{\ensuremath{z}\xspace}
\newcommand{\scalwpgrad}[2]{\ensuremath{{\widetilde{g}^{(#2)}_{#1}}}\xspace}

\newcommand{\nworker}{\ensuremath{n}\xspace}
\newcommand{\ngroup}{\ensuremath{m}\xspace}
\newcommand{\ngrad}{\ensuremath{p}\xspace}
\newcommand{\graddim}{\ensuremath{d}\xspace}
\newcommand{\tgrad}{\ensuremath{\mathbf{g}}\xspace}

\newcommand{\pgrad}[1][\gind]{\ensuremath{\mathbf{g}_{#1}}\xspace}
\newcommand{\wpgrad}[2]{\ensuremath{{\mathbf{\widetilde{g}}^{(#2)}_{#1}}}\xspace}

\newcommand{\bfI}{\ensuremath{\mathbf{I}}\xspace}
\newcommand{\bfP}{\ensuremath{\mathbf{P}}\xspace}

\newcommand{\bfG}{\ensuremath{\mathbf{G}}\xspace}
\newcommand{\bfH}{\ensuremath{\mathbf{H}}\xspace}

\newcommand{\recvec}{\ensuremath{\mathbf{v}}\xspace}

\newcommand{\gind}{\ensuremath{i}\xspace}
\newcommand{\wind}{\ensuremath{j}\xspace}
\newcommand{\vecind}{\ensuremath{k}\xspace}

\newcommand{\sample}[1][\gind]{\ensuremath{\mathbf{x}_{#1}}\xspace}

\newcommand{\nmalicious}{\ensuremath{s}\xspace}

\newcommand{\replfact}[1][]{\ensuremath{\rho_{\textrm{#1}}}\xspace}
\newcommand{\commoh}[1][]{\ensuremath{\kappa_{\textrm{#1}}}\xspace}

\newcommand{\nroundvar}[1][]{\ensuremath{T_{#1}}\xspace}

\newcommand{\localcomp}[1][]{\ensuremath{c_{#1}}\xspace}

\newcommand{\params}{\ensuremath{\boldsymbol{\theta}}\xspace}

\newcommand{\loss}{\ensuremath{\ell}\xspace}
\newcommand{\gditer}{\ensuremath{\tau}\xspace}
\newcommand{\range}[1]{\ensuremath{[#1]}\xspace}

\newcommand{\roundind}{\ensuremath{t}\xspace}

\newcommand{\iresp}{\ensuremath{\mathbf{z}}\xspace}

\newcommand{\noisyiresp}{\ensuremath{\mathbf{\widetilde{z}}}\xspace}
\newcommand{\noise}{\ensuremath{\mathbf{e}}\xspace}

\newcommand{\allocmat}[1][]{\ensuremath{\mathbf{A}_{#1}}}

\newcommand{\defeq}{\overset{\text{\tiny def}}{=}}

\newcommand{\master}{main node\xspace}
\newcommand{\BGC}{$\nmalicious$-BGC\xspace}

\newcommand{\R}{\mathbb{R}}
\newcommand{\C}{\mathbb{C}}

\newcommand{\F}{\mathbb{F}}

\newcommand{\nhonest}{\ensuremath{u}}

\newcommand{\tp}{{\mathsf{T}}}
\newcommand{\onebf}{\boldsymbol{1}}
\newcommand{\zerobf}{\boldsymbol{0}}

\DeclareMathOperator{\dist}{d}
\DeclareMathOperator{\wt}{wt}

\newcommand{\honestset}{\mathcal{H}}

\begin{document}

\title{
    A Unifying Perspective on Byzantine-Resilient Gradient Coding
}

\author{
  \IEEEauthorblockN{Adrian W{\"u}llner}
  \IEEEauthorblockA{
  \textit{Technical University of Munich}\\
  Munich, Germany \\
  adrian.wuellner@tum.de}
  \and
  \IEEEauthorblockN{Christoph Hofmeister}
  \IEEEauthorblockA{
  \textit{Technical University of Munich}\\
  Munich, Germany \\
  christoph.hofmeister@tum.de}
\and
  \IEEEauthorblockN{Luis Massny}
  \IEEEauthorblockA{
  \textit{Technical University of Munich}\\
  Munich, Germany \\
  luis.massny@tum.de}
}

\maketitle

\begin{abstract}
  We consider the problem of Byzantine-resilient gradient coding with local computations and interactive communication.
  Gradient computations are distributed with redundancy from a main node to a number of worker nodes, up to $s$ of which may be controlled by an adversary. Prior work has shown that the required task replication factor can be reduced from $2s+1$ to $s+1$ by allowing the main node to compute a small number of gradients locally. However, existing schemes achieve the minimal number of local computations only if the task replication factor divides the number of worker nodes. We lift this restriction by generalizing and unifying previous approaches.
\end{abstract}


\section{Introduction}

Distributed gradient descent and other distributed gradient-based methods are the backbone of large-scale training of machine learning models~\cite{abadi2016tensorflow,verbraeken2020distributedML}.
A central server (the main node) distributes the computation of gradients over the training data to many worker machines (workers for short) according to a pre-defined data assignment. The goal is to recover an aggregate of all gradients, usually the sum or mean, at the main node.
In the face of unreliable workers, such methods can be safeguarded through redundancy.
Gradient coding~\cite{tandonGradientCoding2017} is a method to exploit structured redundancy for reliably recovering the aggregate, which was initially introduced to mitigate the effects of slow and unresponsive workers, called stragglers. 
Gradient codes of prescribed redundancy can be constructed from expander graphs~\cite{raviv2018expanderGraphs} or from error-correcting codes such as Reed-Solomon codes~\cite{halbawi2018gradientCodesReedSolomon}, which includes the DFT over $\C$~\cite{chenDRACOByzantineresilientDistributed2018}.

Gradient codes can also be employed to mitigate faulty or malicious workers, called Byzantine-resilient.
Mitigating up to $\nmalicious$ malicious workers through a gradient code alone requires a replication factor of $\replfact \geq 2\nmalicious+1$ per task~\cite{chenDRACOByzantineresilientDistributed2018}, which doubles the workers' computation load as compared to $\replfact \geq \nmalicious+1$ for $\nmalicious$ stragglers~\cite{tandonGradientCoding2017}.
However, it is possible to reduce the replication factor to $\replfact = \nmalicious+1$ for $\nmalicious$ malicious workers as well through a small computation overhead at the main node and interactive communication~\cite{hofmeister2025BGC}.
For a fractional repetition data allocation and with any $\nmalicious+1 \leq \replfact \leq 2\nmalicious+1$, the scheme in~\cite{hofmeister2025BGC} achieves the optimal amount of such local computations, which is $\lfloor \frac{\nmalicious}{\replfact-\nmalicious} \rfloor$. Crucially, a fractional repetition data assignment only exists whenever the number of workers is a multiple of $\replfact$.

For general data assignments, similar ideas have been employed for general distributed computing settings, where every single computation result must be recovered at the main node~\cite{rajesh2025byzantine}, rather than just an aggregate. It is shown that the fundamental limit of $\lfloor \frac{\nmalicious}{\replfact-\nmalicious} \rfloor$ local computations holds for any balanced data assignment with a large number of computation tasks. When it is sufficient to recover the sum of individual computation results, as in distributed gradient descent, the scheme of \cite{rajesh2025byzantine} suffers from an excessive communication overhead as compared to an $\nmalicious$-\ac{bgc} scheme.
An $\nmalicious$-\ac{bgc} for general balanced data assignments was proposed in~\cite{jain2024interactive}, which, however, cannot achieve the optimal computation overhead for $\replfact > \nmalicious+1$.

An alternative approach to tolerating adversarial errors in distributed gradient descent is the use of robust aggregation functions~\cite{krum,mediantrimmean,centeredclipping,fixbymix}, which do not require redundancy in task-allocation and are often designed for settings where no knowledge about the training data is present at the main node, like federated learning.
These methods estimate the correct gradient through an outlier-robust statistic over the individual nodes' results.
Though theoretical bounds exist, these robust aggregation functions are typically evaluated empirically and often perform worse against attacks designed in later research~\cite{xie2020foe,baruch2019alie}. In contrast, $\nmalicious$-\ac{bgc} guarantees the exact reconstruction of the gradient, which ensures that the gradient descent algorithm performs exactly as if no malicious workers were present.

In this work, we show how to construct an $\nmalicious$-\ac{bgc} scheme that achieves the optimal computation overhead for any balanced data assignment and for any replication factor $\nmalicious+1 \leq \replfact \leq 2\nmalicious+1$. 
Our scheme recovers DRACO~\cite{chenDRACOByzantineresilientDistributed2018} and the fractional repetition scheme~\cite{hofmeister2025BGC} as special cases, thus, providing a unifying perspective on the problem of $\nmalicious$-\ac{bgc}.
This also unravels the coding-theoretic meaning of group-wise comparisons and the elimination tournament used in prior $\nmalicious$-\ac{bgc} schemes~\cite{hofmeister2025BGC,jain2024interactive}.
We prove the scheme's robustness against up to $\nmalicious$ malicious workers and discuss the communication overhead.

\section{Problem Setting and Preliminaries}
\label{sec:problem-setting}

\emph{Notation:}
  For an integer $a$, let $[a] \defeq \{1, \dots, a\}$.
  Throughout, we use a row vector convention, i.e., a vector of length $\ell$ is denoted as $\mathbf{x} = (x_1, \dots, x_\ell)$.
  For a matrix $\mathbf{A} \in \F^{p \times q}$ and sets $\mathcal{P} \subseteq \range{p},\mathcal{Q} \subseteq \range{q}$, we use $\mathbf{A}_{\mathcal{P},\mathcal{Q}} \defeq (\mathbf{A}_{i,j})_{i \in \mathcal{P}, j \in \mathcal{Q}}$ to denote the submatrix of $\mathbf{A}$ restricted to rows indexed by $\mathcal{P}$ and columns indexed by $\mathcal{Q}$. For $\mathcal{P}=\range{p}$ or $\mathcal{Q}=\range{q}$, we write $\mathbf{A}_{\cdot,\mathcal{Q}}$ or $\mathbf{A}_{\mathcal{P},\cdot}$, respectively. Similarly, $\mathbf{x}_\mathcal{P}$ denotes the vector $\mathbf{x}$ restricted to the coordinates indexed by $\mathcal{P}$.
  We refer by $\onebf_\ell$ and $\zerobf_\ell$ to the all-ones and all-zeros vector of length $\ell$, respectively. We may omit the index when the dimension is apparent from the context.
  For $\mathbf{C} \in \C^{p \times q}$, $\overline{\mathbf{C}}$ denotes its complex conjugate and $\mathbf{C}^\dagger$ denotes its Hermitian.
  The $n$-th canonical basis vector is denoted by $\mathbf{e}_n$, with length being clear from context.
  The $\ell \times m$ all-zeros and all-ones matrices are denoted as $\mathbf{0}_{\ell \times m}$ and $\mathbf{1}_{\ell \times m}$, respectively.
  The Hamming weight, i.e., the number of non-zero positions, of a vector $\mathbf{x}$ is denoted as $\wt(\mathbf{x})$. The minimum Hamming distance of a linear code generated by $\mathbf{A} \in \F^{p \times q}$ is denoted as $\dist(\mathbf{A}) \defeq \min\{ \wt(\mathbf{x}\mathbf{A}) \colon \mathbf{x} \in \F^p,\ \mathbf{x}\mathbf{A} \neq \zerobf \}$.

\paragraph*{Distributed Gradient Descent}
We study the problem setting of~\cite{hofmeister2025BGC}, which we briefly recall.
A model with a $\graddim$-dimensional parameter vector $\params$ is trained by gradient descent using a loss function $\loss\bigl(\params, \sample[] \bigr)$ on $\ngrad$ samples $\sample$, $\gind \in \range{\ngrad}$. In every iteration $\gditer$ of a gradient descent protocol, the current model parameters $\params^{(\gditer)}$ are updated, which needs the sum of the per-sample gradients $\nabla \loss\bigl(\params^{(\gditer)}, \sample\bigr)$ evaluated at the current model parameters. That is, we need the total gradient
\begin{equation*}
  \tgrad^{(\gditer)} \defeq \sum_{\gind \in \range{\ngrad}} \pgrad^{(\gditer)},
  \text{ where }
  \pgrad^{(\gditer)} \defeq \nabla \loss\bigl(\params^{(\gditer)}, \sample\bigr)
  .
\end{equation*}
To parallelize this computation, the \master distributes the data samples with redundancy, such that each sample is available to at least $\replfact$ workers.
After the \master shares $\params^{(\gditer)}$, each worker computes the vectors $\pgrad^{(\gditer)}$ corresponding to their assigned samples. 
The \master collects one encoded response per worker and, after running an interactive protocol, must output $\tgrad^{(\gditer)}$.
We regard all gradients as elements of $\F^\graddim$ for a large finite\footnote{In principle, $\R$ and $\C$ are also possible, as in \cite{chenDRACOByzantineresilientDistributed2018,jain2024interactive,raviv2018expanderGraphs}, but complicate the accounting in the analysis of communication overhead and necessitate careful handling of numerical stability.} field $\F$.
In the regime of interest, $p$, $d$, and $|\F|$ substantially exceed $n$.
Since every iteration poses the same problem, we fix one and drop the index $\gditer$.
 
\paragraph*{Threat model}
Up to $s$ workers are controlled by an adversary.
Any information sent by these \emph{malicious} nodes to the \master can be arbitrarily corrupted.
On the other hand, it is guaranteed that there exists a set of workers $\honestset \subseteq \range{\nworker}$ of size at least $|\honestset|\geq\nworker-\nmalicious$ that give correct responses, but is unknown to the \master.
We do not limit the adversary's knowledge, their computational power, or the ability to coordinate among malicious nodes.
In the presence of up to $\nmalicious$ malicious workers, the \master must be guaranteed to reconstruct $\tgrad$ exactly.

\paragraph*{Data assignment}
We represent the assignment of data samples to workers by the allocation matrix $\allocmat \in \{0,1\}^{\ngrad \times \nworker}$, for which $\allocmat[\gind,\wind]=1$ if and only if sample $\sample$ is assigned to worker $\wind$.
Let $\mathcal{W}(\gind) \subseteq \range{\nworker}$ denote the set of workers holding sample $\gind \in \range{\ngrad}$.
The replication factor of a data allocation is $\replfact = \min_{\gind \in \range{\ngrad}} |\mathcal{W}(\gind)|$. If every partial gradient is computed by exactly $\replfact$ workers, the data allocation is called \emph{balanced}. Examples for balanced data allocations are fractional repetition and cyclic repetition.
The replication factor exceeds $\nmalicious$ by $\nhonest \defeq \replfact-\nmalicious$.

\subsection{Byzantine-resilient Gradient Coding}

\begin{table*}[t]
\caption{Achievability results for balanced data allocations. We list \cite{rajesh2025byzantine} as an uncoded baseline scheme, despite being designed for a separate problem setting. The abbreviations FR and CR refer to Fractional Repetition and Cyclic Repetition, respectively.}
\label{tab:comparison}
\centering
\renewcommand{\arraystretch}{1.5}
\begin{tabular}{lllll}
\toprule
Scheme & Data Allocation & Replication & Comp. overhead & Comm. overhead (uplink) \\
\midrule
DRACO~\cite{chenDRACOByzantineresilientDistributed2018} & FR, CR & $ \geq 2\nmalicious+1$ & $0$ & $0$ \\\hline
Fractional Repetition BGC~\cite{hofmeister2025BGC} & FR ($\replfact$ divides $\nworker$) & $ \geq \nmalicious+1$ & $\leq \lfloor \nmalicious/\nhonest \rfloor$ & $\leq \left( \nmalicious-\bar{\localcomp}(\nhonest-1) \right)
    \left\lceil \log_2 \frac{\ngrad}{\ngroup} \right\rceil
    \left( 1+ \left\lceil \log_2{|\F|} \right\rceil \right)$ \\\hline
Group Comparison BGC~\cite{jain2024interactive} & Any & $ \geq \nmalicious+1$ & $\leq \nmalicious-\nhonest+1$ & $\leq (\nmalicious-\nhonest+1) (\nworker-\replfact+2) \lceil \log_2 \ngrad \rceil \lceil\log_2{|\F|}\rceil$ \\\hline
Logic-based Distributed Computing~\cite{rajesh2025byzantine} & Any & $ \geq \nmalicious+1$ & $\leq \lfloor \nmalicious/\nhonest \rfloor$ & $\geq \graddim (\ngrad-\nworker) \lceil\log_2{|\F|}\rceil$ \\\hline
\textbf{Ours} & Any & $ \geq \nmalicious+1$ & $\leq \lfloor \nmalicious/\nhonest \rfloor$ & $\leq (\nmalicious - \bar{c}(u-1)) \nworker\lceil\log_2\ngrad\rceil\lceil\log_2|\F|\rceil$ \\
\bottomrule
\end{tabular}
\end{table*}

We adhere to the definition of an \BGC scheme from \cite{hofmeister2025BGC}, which we summarize next. 
After the data samples are assigned to the workers according to the allocation matrix $\allocmat$, each worker $\wind$ is first asked to send an initial message, which is a coded vector $\iresp_\wind^{[\ngrad]} \in \F^{\graddim}$,
to the main node.
While the honest workers in $\honestset$ send $\noisyiresp_\wind^{[\ngrad]} = \iresp_\wind^{[\ngrad]}$, the malicious workers send adversarially chosen $\noisyiresp_\wind^{[\ngrad]}$ instead. 
We summarize the received messages as a matrix $\widetilde{\mathbf{Z}}^{\range{\ngrad}} \in \F^{\graddim \times \nworker}$ where $\widetilde{\mathbf{Z}}^{\range{\ngrad}}_{\cdot,\wind} = \left(\noisyiresp_\wind^{[\ngrad]}\right)^\tp$.
Then, the main node runs an interactive protocol for a certain number of rounds $\nroundvar$.
In each round $\roundind=1,2,\dots,\nroundvar$, the main node sends subsequent requests to some or all workers, the recipients answer with coded responses, and the main node optionally performs the local computation of one or multiple partial gradients $\pgrad$ at the end. After the interactive protocol, it returns the total gradient $\tgrad$.

We evaluate an \BGC scheme by the following figures of merit, following~\cite{hofmeister2025BGC,jain2024interactive,rajesh2025byzantine}:
\begin{itemize}
  \item The \textbf{replication factor} $\rho$ is the minimum number of workers each sample is assigned to.
  \item The number of \textbf{local computations} $c$ is the total number of partial gradients the \master computes locally.
  \item The \textbf{communication overhead}\footnote{Note, that some prior works did not explicitly include the downlink communication from the main node to the workers in the communication overhead, which is typically small. The initial transmission of one encoded gradient per worker, costing $nd$ scalars from $\F$ is not included in $\commoh$.} $\commoh$ is the number of bits exchanged between the workers and the main node during the interactive protocol.
\end{itemize}

An overview of achievability results including the scheme defined in \cref{sec:unif} is given in \cref{tab:comparison}. 
Every \BGC scheme for a balanced allocation must have $c \geq \lfloor s/u \rfloor$. This was proven explicitly for fractional repetition allocations through a symmetrization attack~\cite{hofmeister2025BGC}. The symmetrization attack generalizes to any balanced allocation with $\nworker \ll \ngrad$~\cite{rajesh2025byzantine}, and thus, gives the same bound in that case.

\subsection{Gradient Code} \label{sec:gradcode}
We give a unified definition of a gradient code for both the tolerance of stragglers and malicious workers, through the minimum distance of the code, which we require to equal the replication factor $\replfact$.
The definition applies to the gradient codes constructed in prior works for cyclic and fractional repetition data allocations, e.g.,~\cite{tandonGradientCoding2017,chenDRACOByzantineresilientDistributed2018}. 
As we show by our general construction in \cref{sec:constr}, such a gradient code always exists for large enough $|\F|$.

\begin{definition}[Gradient Code and Reconstruction Vector] \label{def:gradientcode}
    A matrix $\mathbf{G} \in \F^{\ngrad \times \nworker}$ is called an $(\nworker,\ngrad,\replfact)$-gradient code for the allocation $\allocmat$ with replication factor $\replfact$ if
    \begin{enumerate}[label=(\roman*)]
      \item\label{gc:support} $\allocmat[\gind,\wind]=0 \implies \bfG_{\gind,\wind} = 0$, for all $\gind \in [\ngrad], \wind \in [\nworker]$,
        \item\label{gc:dmin} $\dist(\bfG) = \replfact$, and
        \item\label{gc:recvec} there exists a vector $\recvec\in \F^{\nworker}$ such that $\mathbf{G} \recvec^\tp = \onebf_p^\tp$.
    \end{enumerate}
    Any such $\recvec$ is called a \emph{reconstruction vector} for $\bfG$.
\end{definition}
We will make use of a parity check matrix $\bfH$ of the code generated by $\bfG$, which can always be computed by Gaussian elimination on $\bfG$, while dropping zero rows. For instance, if $\bfG$ can be reduced to $(\bfI\,|\,\bfP)$, then $\bfH = (-\bfP^\tp |\, \bfI\,)$ \cite{macwilliams1977theory}.
Condition \ref{gc:dmin} requires that any set of $\rho-1$ columns of $\bfH$ is linearly independent.

\begin{remark}
  Condition \ref{gc:dmin} requires the matrix $\mathbf{G}$ to be a generator matrix of a linear code with minimum Hamming distance $\replfact$.
  This is the largest possible value satisfying \ref{gc:support} and \ref{gc:recvec}: by \ref{gc:support}, row~$\gind$ has weight at most $|\mathcal{W}(\gind)|$, hence $\dist(\bfG) \le \min_{\gind \in [\ngrad]} |\mathcal{W}(\gind)| = \replfact$; and every row of $\bfG$ is non-zero due to \ref{gc:recvec}.
  The gradient code inherits the error detection and error correction properties of that linear code.
  Namely, it is possible to detect any $\nmalicious$ errors or correct any $\nmalicious$ erasures (across individual workers' messages) if $\replfact \geq \nmalicious+1$; and it is possible to correct any $\nmalicious$ errors if $\replfact \geq 2\nmalicious+1$ using a nearest neighbor decoder \cite{macwilliams1977theory}.
  Contrary to a common convention in coding theory, the matrix $\bfG$ does not have full row rank, and the dimension of the code generated by $\bfG$ is typically much smaller than the number of rows of $\bfG$ in our regime of interest. The mapping $\bfG$ may not be injective.
\end{remark}

\subsection{Construction of a Gradient Code} \label{sec:constr}
We provide a construction of an $(\nworker,\ngrad,\replfact)$-gradient code $\bfG\in \F^{\ngrad \times \nworker}$ for an arbitrary data allocation $\allocmat$ with replication factor $\replfact$, with $n\leq |\F|$.
Choose a matrix $\tilde{\bfH} \in \F^{(\replfact-1) \times \nworker}$ and a vector $\recvec\in\F^\nworker$ and construct
\begin{equation}
\label{eq:hatH}
\hat{\bfH} = \begin{pmatrix}\tilde{\bfH}\\\recvec\end{pmatrix},
\end{equation}
such that any $\replfact$ columns of $\hat{\bfH}$ and any $\replfact-1$ columns of $\tilde{\bfH}$ are linearly independent. This means that $\tilde{\bfH}$ and $\hat{\bfH}$ are parity check matrices of nested MDS codes.
Provided that $|\F|\geq n$, suitable $\tilde{\bfH}$ and $\hat{\bfH}$ can be constructed by scaling the columns of the parity check matrix of a Reed-Solomon code.

Let $\bfG_{i,j} = 0$ for $j \notin \mathcal{W}(i)$, so that condition \ref{gc:support} is satisfied by definition. Derive the remaining entries as a solution to the system of equations
\begin{equation}
    \label{eq:G-system}
    \bfG_{i,\mathcal{W}(i)} \hat{\bfH}_{\cdot,\mathcal{W}(i)}^\tp = \mathbf{e}_{\replfact}, \qquad i \in [\ngrad].
\end{equation}
By \eqref{eq:G-system}, it holds that $\bfG\recvec^\tp = \onebf^\tp$, thus, satisfying condition \ref{gc:recvec}; and $\bfG\tilde{\bfH}^\tp = \zerobf$.
Recalling that any $\replfact-1$ columns of $\tilde{\bfH}$ are linearly independent, the latter implies that $\wt(\mathbf{x} \mathbf{G}) \geq \replfact$ whenever $\mathbf{x}\mathbf{G} \neq \zerobf_\nworker$. Conversely, $\mathbf{G}$ contains a row with only $\replfact$ nonzero entries by definition, i.e., there is an $\mathbf{x} \neq \zerobf_\ngrad$ for which $\wt(\mathbf{x} \mathbf{G}) = \replfact$. Hence, condition \ref{gc:dmin} is also satisfied. As a result, $\bfG$ is an $(\nworker,\ngrad,\replfact)$-gradient code.
Note that, in general $\tilde{\bfH}$ is a parity check matrix of a supercode of the code generated by $\bfG$, not necessarily a parity check matrix of the code.

\section{Unified Byzantine-Resilient Gradient Coding} \label{sec:unif}

\subsection{Overview}
\label{sec:overview}
We first describe our \BGC scheme next.
For ease of notation and without loss of generality, we present the scheme for $\graddim=1$. Thus, in this section, we denote $\pgrad$, $\wpgrad{\gind}{\wind}$, $\iresp_{\wind}$, $\noisyiresp_\wind$, and $\widetilde{\mathbf{Z}}^{\range{\ngrad}}$ as $\scalpgrad$, $\scalwpgrad{\gind}{\wind}$, $\scaliresp_{\wind}$, $\scalnoisyiresp_\wind$, and $\noisyiresp^{[\ngrad]}$, respectively. The encodings and parity checks we describe for the initial messages are in general applied to each of the messages' $\graddim$ dimensions.

The scheme starts with an $(\nworker,\ngrad,\replfact)$-gradient code $\bfG$.
Through at most a fixed number $\nroundvar$ of interactive rounds, the scheme aims to eliminate all malicious responses successively. Starting from $\mathcal{R}_0=\range{\nworker}$, the scheme keeps track of the remaining honest candidates $\mathcal{R}_\roundind \supseteq \honestset$, $\roundind=1,2,\dots,\nroundvar$, and performs the following steps. An upper bound on the number of malicious workers in $\mathcal{R}_\roundind$ is given by $\nmalicious_\roundind \defeq \nmalicious - (\nworker-|\mathcal{R}_\roundind|)$.

  \paragraph{\bf Initial Messages}
    Before the interactive protocol starts, each worker $\wind \in \range{\nworker}$ is asked to encode their gradients according to $\bfG$ and to send
    $\scaliresp_\wind^{[\ngrad]} = \sum_{\gind \in [\ngrad] \colon \allocmat[\gind,\wind] \neq 0} \bfG_{\gind, \wind} \scalpgrad$
    to the main node.
    The received messages jointly form a noisy codeword
    \begin{equation}
        \label{eq:initial-response}
      \noisyiresp^{[\ngrad]} = (\scalnoisyiresp_1^{[\ngrad]},\dots,\scalnoisyiresp_\nworker^{[\ngrad]}) = \iresp^{[\ngrad]} + \noise =  (\scalpgrad[1],\dots,\scalpgrad[\ngrad]) \bfG + \noise,
    \end{equation}
    with an error vector $\mathbf{e}\in \F^\nworker$.

  \paragraph{\bf Parity Check and Decoding}
    In each round $\roundind$, the main node 
    computes a parity check matrix $\bfH^{\mathcal{R}_\roundind}$ and a reconstruction vector $\recvec^{\mathcal{R}_\roundind}$ (see \cref{sec:parity-check-and-reconstruction}). The main node proceeds based on the parity check:
    \begin{align}
        \label{eq:parity-check}
        \noisyiresp_{\mathcal{R}_\roundind}^{[\ngrad]} (\bfH^{\mathcal{R}_\roundind})^\tp.
    \end{align}
    \begin{itemize}
        \item If the parity check evaluates to zero, the main node can reconstruct the gradient using $\recvec^{\mathcal{R}_\roundind}$ (see \emph{Reconstruction}).
        \item Otherwise, if $\nmalicious_\roundind < u$,
        the main node applies a nearest neighbor decoder to the responses to recover $\tgrad$.
        \item If the parity check fails and $\nmalicious_\roundind \geq u$, the main node initiates an interactive tournament.
    \end{itemize}
  \paragraph{\bf Interactive Tournament}
     The main node partitions the current gradient set $\mathcal{T}$, initially $\mathcal{T} = [\ngrad]$, into two halves $\mathcal{T}_L$ and $\mathcal{T}_R$ and requests an encoding%
     \footnote{The encoding during the interactive tournament is always performed on a single dimension for which the parity check failed, to reduce the communication overhead.}
     for the first half as
    \begin{align}
        \label{eq:tournament-encoding}
      \scalnoisyiresp_\wind^{\mathcal{T}_L} &= \sum_{\gind \in \mathcal{T}_L \colon \allocmat[\gind,\wind] \neq 0} \bfG_{\gind, \wind} \scalwpgrad{\gind}{\wind}.
    \end{align}
    Responses of workers encoding no gradient of $\mathcal{T}_L$ are disregarded.
    The complementary value for the second half is not explicitly sent, but inferred as
    $\scalnoisyiresp_\wind^{\mathcal{T}_R} = \scalnoisyiresp_\wind^{\mathcal{T}} - \scalnoisyiresp_\wind^{\mathcal{T}_L}$.
    The main node performs a parity check
    $\noisyiresp_{\mathcal{R}_\roundind}^{\mathcal{T}_L} (\bfH^{\mathcal{R}_\roundind})^\tp$
    similar to \eqref{eq:parity-check}.
    If it fails, the main node sets $\mathcal{T} \leftarrow \mathcal{T}_L$; otherwise, $\mathcal{T} \leftarrow \mathcal{T}_R$.
    
    The main node recursively halves $\mathcal{T}$ in this way until $\mathcal{T} = \{\gind\}$ is a singleton. Any worker $\wind$ that holds no gradient in $\mathcal{T}_R$, i.e., $\allocmat[\gind,\wind] = 0$ for all $\gind \in \mathcal{T}_R$, but has a non-zero (derived) response $\scalnoisyiresp_\wind^{\mathcal{T}_R}$, is exposed immediately as malicious (\emph{structure violation}). If there are such workers, we exclude them from $\mathcal{R}_{\roundind+1}$ and proceed to the next round.
    
    If the recursion ends with $\mathcal{T} = \{\gind\}$ without a structure violation, the main node computes worker $\wind$'s \emph{claimed} value for $\scalpgrad[\gind]$ as $\scalwpgrad{\gind}{\wind} \defeq \scalnoisyiresp_\wind^{\{\gind\}} / \bfG_{\gind,\wind}$ for each worker $\wind$ with $\bfG_{\gind,\wind} \neq 0$.
    False claims are exposed in one of three ways:
    \begin{itemize}
        \item If at least $s_\roundind+1$ of the claimed gradient values agree, they must be correct. 
        \item If fewer than $\nhonest$ workers agree on a particular value, the value is incorrect.
        \item Otherwise, at least two distinct claims are each supported by at least $\nhonest$ workers and the main node computes the true value of $\scalpgrad$ locally.
    \end{itemize}
    The set $\mathcal{B}_\roundind$ of workers with a false claim or a structure violation is excluded from future rounds, i.e., $\mathcal{R}_{\roundind+1} = \mathcal{R}_\roundind \setminus \mathcal{B}_\roundind$.
 
  \paragraph{\bf Reconstruction}
    If the parity check in \eqref{eq:parity-check} is successful, the main node reconstructs
    \begin{equation}
        \label{eq:reconstruction}
        g = \noisyiresp_{\mathcal{R}_\roundind}^{[\ngrad]} (\recvec^{\mathcal{R}_\roundind})^\tp.
    \end{equation}

\subsection{Correctness of the Scheme}
The adversary adds an error $\noise$ with $\wt(\noise) \leq \nmalicious$ to a codeword of $\bfG$, cf.~\eqref{eq:initial-response}. Since $\dist(\bfG) = \rho > \nmalicious$, every non-zero error yields a non-zero syndrome and is thus detected.
Every non-zero syndrome leads to the elimination of a malicious worker, so that the scheme terminates after $\nroundvar\leq\nmalicious$ rounds.

\begin{lemma}
  \label{lem:isolation}
If the syndrome of $\noisyiresp_{\mathcal{R}_\roundind}^{[\ngrad]}$ is non-zero, the interactive tournament eliminates at least one malicious and no honest worker.
\end{lemma}
\begin{proof}
Since $\scalnoisyiresp_\wind^{\mathcal{T}_R} +  \scalnoisyiresp_\wind^{\mathcal{T}_L} = \scalnoisyiresp_\wind^{\mathcal{T}}$,
at least one of $\scalnoisyiresp_\wind^{\mathcal{T}_R}$ and $\scalnoisyiresp_\wind^{\mathcal{T}_L}$ has a non-zero syndrome, and the tournament continues with this half.
This argument applies recursively. As $|\mathcal{T}|$ halves in each step, the recursion ends with either a structure violation or a singleton $\mathcal{T} = \{\gind\}$.
A structure violation exposes malicious workers immediately.
Otherwise, at $\mathcal{T} = \{\gind\}$, the claimed values cannot all coincide, since the syndrome is non-zero.
Hence, there is a malicious worker claiming a false value, who is exposed by a majority vote or a local computation as described at the end of step $c)$.
\end{proof}
The elimination of a worker corresponds to a puncturing of the code generated by $\bfG$ at the positions of the eliminated workers.
The punctured code is generated by $\bfG^{\mathcal{R}_\roundind} \defeq \bfG_{\cdot,\mathcal{R}_\roundind}$, and has a minimum distance of at least $\replfact - (\nworker - |\mathcal{R}_\roundind|)$.
Since at most $\nmalicious_t = \nmalicious - (\nworker - |\mathcal{R}_\roundind|)$ of the remaining workers are malicious in round $\roundind$, all future errors remain detectable.
Similarly, since $d(\bfG) = \replfact$, the code generated by $\bfG$ tolerates up to $\replfact-1$ erasures, i.e., every codeword of this code is uniquely determined by the positions in $\mathcal{R}_\roundind$ whenever $\nworker - |\mathcal{R}_\roundind| \leq \replfact - 1$.
As only malicious workers are eliminated, $\nworker - |\mathcal{R}_\roundind| \leq \nmalicious < \replfact$ holds throughout, and hence there exists a reconstruction vector $\recvec^{\mathcal{R}_\roundind}$ with $\bfG^{\mathcal{R}_\roundind} \left(\recvec^{\mathcal{R}_\roundind}\right)^\tp = \onebf^\tp$.
Combining these results, every non-zero syndrome leads to the elimination of at least one malicious worker, while the punctured code still detects all remaining errors and admits a reconstruction vector.
Hence, after at most $\nmalicious$ rounds, the syndrome of $\noisyiresp_{\mathcal{R}_{\nroundvar}}^{[\ngrad]}$ is zero and $\recvec^{\mathcal{R}_{\nroundvar}}$ reconstructs the total gradient $\tgrad$.
Moreover, as soon as $\nmalicious_\roundind < \nhonest$ in some round $\roundind$, the nearest neighbor decoder recovers $\tgrad$ directly, which can terminate the procedure earlier.

\subsection{Parity Check Matrices and Reconstruction Vectors}
\label{sec:parity-check-and-reconstruction}
The parity check \eqref{eq:parity-check} and the reconstruction \eqref{eq:reconstruction} operate on $\noisyiresp_{\mathcal{R}_\roundind}^{[\ngrad]}$. As discussed above, we can view the restriction to $\mathcal{R}_\roundind$ as an erroneous codeword generated by the punctured $\bfG^{\mathcal{R}_\roundind}$, for which a reconstruction vector $\recvec^{\mathcal{R}_\roundind}$ exists, since every codeword $\iresp^{[\ngrad]}$ is uniquely defined by $\noisyiresp_{\mathcal{R}_\roundind}^{[\ngrad]}$.
In particular, this fact implies that there exists a linear mapping $\mathbf{U}^{\mathcal{R}_\roundind}$ such that $\noisyiresp_{\mathcal{R}_\roundind}^{[\ngrad]} \mathbf{U}^{\mathcal{R}_\roundind} = \iresp^{[\ngrad]}$.
By the properties of the gradient code $\bfG$, there exists a vector $\recvec$ such that
\begin{align*}
    \noisyiresp_{\mathcal{R}_\roundind}^{[\ngrad]} \mathbf{U}^{\mathcal{R}_\roundind} \recvec^\tp
    &= \iresp^{[\ngrad]} \recvec^\tp
    \overset{(\ref{eq:initial-response})}{=} (\scalpgrad[1],\dots,\scalpgrad[\ngrad]) 
    \bfG \recvec^\tp
    = g.
\end{align*}
Hence, we can choose $\recvec^{\mathcal{R}_\roundind} \defeq \recvec \left(\mathbf{U}^{\mathcal{R}_\roundind}\right)^\tp$, which satisfies \eqref{eq:reconstruction}.
The matrix $\bfH^{\mathcal{R}_\roundind}$ can be found by computing a parity check matrix of the code generated by $\bfG^{\mathcal{R}_\roundind}$.

\subsection{Analysis of the Communication Overhead}
To bound the number of interactive communication rounds $\nroundvar$, we count how many malicious workers each round removes.
By Lemma~\ref{lem:isolation}, every round removes at least one malicious.
Nonetheless, if a round ends in a local computation, then two distinct values are each claimed by at least $\nhonest$ workers, and all workers claiming the false value are removed.
When less than $\nhonest$ malicious workers remain, the scheme terminates with nearest neighbor decoding.

In the worst case, the adversary loses as few malicious workers per round as possible, i.e., one in a round without and $\nhonest$ in a round with a local computation.
Since at most $\nmalicious$ malicious workers can be removed in total, we have $(\nroundvar - \localcomp) \cdot 1 + \localcomp \cdot u \leq \nmalicious$, i.e., $\nroundvar \leq \nmalicious - c(u-1)$.
If $c = 0$, the nearest neighbor decoder ends the procedure as soon as fewer than $u$ malicious workers remain, so only $\nmalicious - (u-1)$ of them have to be removed by rounds, i.e., $\nroundvar \leq \nmalicious - (u-1)$.
In total, we have
$\nroundvar \leq \nmalicious - \bar{c}(u-1), \text{ where } \bar{c} \defeq \max\{1, c\}$.

For the analysis of the communication overhead, we assume that the gradients $\mathbf{g}_i \in \F^{d}$ are quantized, i.e., $\F$ is finite.
Since the parity check \eqref{eq:parity-check} on the messages $\widetilde{\mathbf{Z}}^{[\ngrad]}_{\cdot,\mathcal{R}_\roundind}$ is evaluated on each coordinate $\vecind \in \range{\graddim}$ independently,
each round of the interactive tournament can be restricted to a single coordinate $\widetilde{\mathbf{Z}}^{[\ngrad]}_{\vecind,\mathcal{R}_\roundind}$ for which the parity check fails.
Therefore, the workers need to send only the $\vecind$-th entry of each requested response.
The protocol incurs the following communication overhead.
\begin{itemize}
  \item \emph{Uplink:} In each of the $\lceil\log_2\ngrad\rceil$ steps of an interactive tournament, at most $\nworker$ workers send one element of $\F$, i.e., at most $\kappa_{up}\le \nroundvar\nworker\lceil\log_2\ngrad\rceil\lceil\log_2|\F|\rceil$ bits.
  \item \emph{Downlink:} In each round, the main node sends the coordinate $\vecind$ using $\lceil\log_2\graddim\rceil$ bits and, in each step after the first, one bit indicating the chosen half, i.e., at most $\kappa_{down} \le \nroundvar\nworker\bigl(\lceil\log_2\graddim\rceil + \lceil\log_2\ngrad\rceil - 1\bigr)$ bits.
\end{itemize}
In sum:
$\kappa \leq \nroundvar\nworker\bigl( \lceil\log_2\ngrad\rceil(\lceil\log_2|\F|\rceil + 1) + \lceil\log_2\graddim\rceil - 1 \bigr)$.

\balance
\section{Generalization of Previous Schemes}
 \label{sec:discussion}
As an application of our findings, we show how our scheme recovers previous approaches as special cases.

\paragraph{DRACO with Cyclic Repetition}
As a first special case, we can recover the $\nmalicious$-\ac{bgc} from~\cite{chenDRACOByzantineresilientDistributed2018} when $\allocmat$ is cyclic and $\replfact=2\nmalicious+1$.
Following~\cite{chenDRACOByzantineresilientDistributed2018}, we choose $\mathbb{F} = \mathbb{C}$, and $n = p = P$
and let
$\mathbf{C}\in\mathbb{C}^{P\times P}$ be the unitary Vandermonde matrix over the
$P$-th root of unity, whose rows carry consecutive powers. We use $\mathbf{C}_L$,
$\mathbf{C}_R$ to denote its first $P-2s$ and last $2s$ rows, respectively.
DRACO's encoding matrix is
$\mathbf{W} \defeq \begin{pmatrix}\mathbf{Q} & \mathbf{1}^\tp_P\end{pmatrix}\mathbf{C}_L$, \, with $\mathbf{Q}$ chosen such that $\mathbf{W}_{\gind,\cdot}$
vanishes on the workers not holding gradient $\gind$.

We recover their encoding matrix $\mathbf{W}$ by the construction of $\mathbf{G}$ in \cref{sec:constr} with

\begin{equation}
\label{eq:draco-choice}
\tilde{\bfH} \defeq \overline{\mathbf{C}}_R, \qquad
\mathbf{v} \defeq \overline{\mathbf{C}}_{P-2s,\cdot} \quad.
\end{equation}

Note that $\tilde{\bfH}$ and $\hat{\bfH}$ consist of $\rho-1$ and $\rho$ consecutive conjugated rows of $\mathbf{C}$, respectively. Any $\rho-1$ columns of $\tilde{\bfH}$ and any $\rho$ columns of $\hat{\bfH}$ form scaled Vandermonde matrices, and thus, are linearly independent, meeting our requirements from \cref{sec:constr}.
Since $\mathbf{C}$ is unitary, $\mathbf{C}_L\tilde{{\bfH}}^\tp = \mathbf{C}_L\mathbf{C}_R^\dagger = \mathbf{0}$ and $\mathbf{C}_L\mathbf{v}^\tp = \mathbf{e}_{P-2s}^\tp$, so $\mathbf{W}\tilde{{\bfH}}^\tp = \mathbf{0}$ and $\mathbf{W}\mathbf{v}^\tp = \mathbf{1}_P^\tp$.
Hence, $\mathbf{W}$ solves \eqref{eq:G-system}
and $\mathbf{G} = \mathbf{W}$ by uniqueness of this solution.
Since $\replfact = 2\nmalicious+1$ implies $\nmalicious < \nhonest$, the scheme directly applies the nearest codeword decoder without any interaction or local computation, and thus, coincides with DRACO up to the choice of decoder.

\paragraph{Fractional Repetition}
As another special case, our scheme recovers the \BGC from~\cite{hofmeister2025BGC}
when $\nworker = m\rho$, $m$ divides $\ngrad$, and $\allocmat$ is fractional repetition with $m$ groups $\mathcal{W}_1, \dots, \mathcal{W}_m \subseteq \range{\nworker}$ of size $\rho$, where group $\ell$ holds the $\ell$-th block of $\ngrad/m$ gradients.
Since the groups share neither workers nor gradients, fractional repetition decomposes into $m$ independent repetition codes, and we can apply our construction to each group separately.%
\footnote{Our construction can be applied to all groups jointly, but gives a less intuitive $\hat{\bfH}$. We chose to present the more intuitive group-wise construction.}
That is, we construct $\bfG_\ell \in \F^{\frac{\ngrad}{m} \times \rho}$ for each group $\ell$ and obtain
\[
  \bfG =
  \begin{pmatrix}
    \bfG_1 & \zerobf & \cdots & \zerobf \\
    \zerobf & \bfG_2 & \cdots & \zerobf \\
    \vdots & & \ddots & \vdots \\
    \zerobf & \zerobf & \cdots & \bfG_{m}
  \end{pmatrix}.
\]
To construct $\bfG_\ell$ for each group $\ell$, we choose
\[
  \tilde{\bfH}_\ell \defeq
  \begin{pmatrix}
    1 & -1 &        &    \\
      & \ddots & \ddots &    \\
      &        & 1      & -1
  \end{pmatrix} \in \F^{(\rho-1) \times \rho},
  \qquad
  \recvec_\ell \defeq \tfrac{1}{\rho}\onebf_\rho,
\]
and $\hat{\bfH}_\ell \defeq ( \tilde{\bfH}_\ell^\tp | \recvec_\ell^\tp)^\tp$ similar to \eqref{eq:hatH}.
$\tilde{\bfH}_\ell$ is the parity check matrix of a repetition code of length $\rho$, which is MDS with minimum distance $\rho$. Thus, any $\rho-1$ columns of $\tilde{\bfH}_\ell$ are linearly independent. 
Moreover, every linear combination of the rows of $\tilde{\bfH}_\ell$ vanishes on $\onebf_\rho^\tp$, since $\tilde{\bfH}_\ell \onebf_\rho^\tp = \zerobf_{\rho-1}^\tp$, whereas $\mathbf{v}_\ell\onebf_\rho^\tp = 1$. Hence, $\mathbf{v}_\ell$ is linearly independent of the $\rho-1$ linearly independent rows of $\tilde{\bfH}_\ell$.
In summary, $\tilde{\bfH}_\ell$ and $\hat{\bfH}_\ell$ satisfy the requirements of our construction. It can be verified that $\bfG_\ell \defeq \onebf_{\frac{\ngrad}{m} \times \rho}$ solves~\eqref{eq:G-system} for $\hat{\bfH}_\ell$ and $\mathcal{W}(\gind) = \range{\rho}$, $\gind \in \range{\frac{\ngrad}{m}}$.
This gives a fractional repetition gradient code $\bfG$.

As it can be observed in \cref{tab:comparison}, our scheme has the same number of local computations as~\cite{hofmeister2025BGC}, but its communication overhead is larger. The reason is that tailoring a scheme to the specific fractional repetition data assignment admits certain optimizations which are not possible in the general case.

\section{Summary and Outlook}
This work presented a unifying perspective by introducing a novel \ac{bgc} scheme that achieves the minimal computation overhead for any balanced data assignment, including a general construction of suitable gradient codes, and analyzed its communication overhead. We showed how our scheme recovers prior \ac{bgc} schemes as special cases.
As future work, we consider the integration of communication-efficient gradient codes~\cite{yeCommunicationComputationEfficientGradient2018,kadhe2020communicationEfficient,cao2022adaptiveGradientCoding} and the development of numerically stable algorithms when working over real or complex alphabets.
Another open problem is the derivation of fundamental lower bounds on the communication overhead and the number of interactive rounds.

\clearpage
\section*{Statement of AI Use}
The authors acknowledge the use of Claude Opus 5.5 (Anthropic), throughout the writing of the paper.
It was used for text phrasing, including the paraphrasing of the system model of~\cite{hofmeister2025BGC} in \cref{sec:problem-setting}, and for validation of notation and arguments.
Moreover, the initial idea of imposing the parity check matrix and reconstruction vector jointly as a single linear system with a canonical unit vector as right-hand side in~\eqref{eq:G-system} originated from a discussion with the AI system.
The authors take full responsibility for the contents in this manuscript.

\bibliographystyle{ieeetr}
\bibliography{references.bib}

\end{document}